# Passive, Frequency-Coded Wireless Moisture Sensors Enabled by High-Performance Guided-SAW Resonators

Anne-Marie Zaccarin[1], Aakash Agarwal[1], Michael D. Machold[2], Muhammad Zubair Aslam[1], Elizabeth V. Schell[1], Mark G. Allen[1], Kevin T. Turner[2], Roy H. Olsson III[1]

*[1]Department of Electrical and Systems Engineering, University of Pennsylvania, Philadelphia, PA, USA*
*[2]Department of Mechanical Engineering and Applied Mechanics, University of Pennsylvania, Philadelphia, PA, USA*

## Abstract

Precision agriculture systems enabled by low-cost, high-density biodegradable sensors can help maximize agricultural production efficiency. Passive sensor nodes relying on the tuning of RFID chips are limited by the poor quality-factor of integrated inductors. Here, a fully passive wireless sensing system with sensor nodes leveraging high-performance piezoelectric resonators is presented. A sensor node composed of a high-performance shear-horizontal surface acoustic wave piezoelectric resonator, a capacitive moisture sensor, and an antenna is shown to wirelessly measure changes in relative humidity. The sensing system’s compatibility with sensor nodes fabricated using biodegradable substrates and conductors is demonstrated. The wireless range of this sensor node is 4x larger than previously reported inductively coupled capacitive moisture sensors printed on the same biodegradable substrate. A methodology to further increase the sensing system interrogation range is outlined and experimentally validated.

---

Modern industrial agricultural practice requires vast amounts of land, resources, energy, and labor. Approximately one third of the earth’s land area and 70% of global freshwater usage is tied to agricultural production[1]. Worryingly, 40% of global agricultural production depends on unsustainable groundwater extraction for irrigation, with some of the water lost to evaporation and runoff [2–4]. Further strain is placed on agricultural production to meet the needs of a continuously increasing global population[5].Thus, precision agriculture systems can help maximize agricultural production efficiency through high spatial density monitoring of crop health and soil properties[6,7].

For precision agriculture systems to be widely adopted, overall costs must remain low. The sustainable scaling of such systems relies on the deployment of small, inexpensive, and biodegradable sensors. Current commercial soil moisture sensor systems are comprised of a buried sensor node connected, through cabling, to a data logger. Data loggers are expensive, and rely on external power to wirelessly transmit sensor data. Additionally, at the end of their useful lifetime, each sensor node must be removed from the field, driving up operational costs[8–10]. Thus, current commercial soil moisture sensors for agriculture are severely limited by their cost, power demand, data transmission apparatus and lack of biodegradability. Passive wireless sensors fabricated entirely from biodegradable materials have been the subject of research, but their communication ranges are prohibitively small for large scale agricultural adoption[11–14].

Wireless sensor technology falls into two categories, active or passive sensors. Active sensors require a local power supply in the form of a battery, while passive sensors rely on the radio frequency (RF) energy from the interrogator to power its circuitry. Although active sensors offer better interrogation ranges, their performance is limited by their power consumption (and associated battery life). Battery maintenance drives up operational costs making them less suitable for precision agriculture sensing applications.

Passive wireless sensors exploiting CMOS RFID chips rely on the tuning of resonant antennas[15]. The sensor node backscatter communication range is limited by its quality factor. These antenna-chip sensor nodes are, essentially, parallel inductor-capacitor circuits, which have quality factors (Q) on the order of 100, and communication distances up to 4 m [16–18]. A move away from low-Q integrated inductors allows longer interrogation range. CMOS-free passive wireless sensor nodes using RF cavities with a Q of 1000 at 2.4 GHz have been successfully interrogated at distances up to 8 m[19], but their theoretical interrogation distance is up to 40 m. However, these cavities are prohibitively large ($\approx 706$ $cm^3$) for most IoT applications.

Integrated acoustics make possible miniaturized high-Q devices. The dimensions of microacoustic resonators are set by the sound velocity in the material. Because the speed of sound is orders of magnitude smaller than the speed of light, this allows the miniaturization of acoustic resonators at RF frequencies when compared to their electromagnetic counterparts. The use of piezoelectric surface acoustic wave (SAW) devices for wireless sensing applications has been the subject of extensive research[20–22]. Most SAW-based wireless sensors rely on delay lines. An antenna is connected to an interdigitated electrode transducer which converts electrical energy into acoustic energy and launches a SAW in the sensor’s piezoelectric material. Carefully positioned partial reflectors reflect this energy back to the interdigitated electrodes and subsequently the antenna which emits RF pulses with varying delays. Coatings can be applied on portions of the sensor surface so that changes in measurand modulate the sound velocity in these areas, modifying the delay between the series of pulses[20,22–27]. Because these types of sensor nodes rely on reflections within the sensor node, they are inherently lossy and have a limited useful interrogation range of less than 2 m[27].

By using microacoustic resonators to measure frequency shifts, loss can be minimized. Microacoustic resonators connected in series with capacitive sensors can be employed for frequency-coded sensing, where the resonant frequency of the sensor node is modulated by changes in sensor capacitance. Resonator performance is determined by its ability to store energy (Q) and its efficiency at transferring energy between the electrical and acoustic domains (electromechanical coupling coefficient, $K^2$). The maximal frequency shift of the system is directly proportional to the $K^2$ of the resonator, while sensor sensitivity (or minimum detectable frequency shift $\Delta f_{min}$) improves with Q.

Through careful design choices in resonator geometry and in material selection, microacoustic resonators can be readily fabricated with Q-factors over an order of magnitude larger than those of passive RFID chips. High figure-of-merit ($FOM = K^2 \times Q$) microacoustic resonators have been fabricated using a variety of materials and vibration modes [28–32]. The operating frequency of bulk acoustic wave resonators depends on the piezoelectric material thickness, limiting the number of designs that can be fabricated in a given process. Lamb-wave resonators (LWRs) and SAWs are both lithographically defined, allowing for flexibility in fabrication. High-Q LWRs have been fabricated using aluminum nitride, but have prohibitively low electromechanical coupling[29,33–35], while scandium alloyed aluminum nitride enhances the $K^2$, their quality factor remains lower than incredibly high performance (IHP) SAW resonators[29,33,35–38].

The Q-factor of SAW resonators fabricated on bulk piezoelectric materials are limited by evanescent waves traveling towards the bulk of the material[39]. Novel SAW confinement techniques using low acoustic velocity piezoelectric materials such as lithium tantalate (LT) on high velocity substrates have enabled the fabrication of microacoustic resonators with Q-factors in the thousands and $K^2$ larger than 5%[40–42]. Additionally, the presence of $SiO_2$ and its positive temperature coefficient of frequency (TCF) can offset the large negative TCF of LT, improving the resonator's temperature stability[40]. Good temperature stability in outdoor applications, such as agricultural sensors, is desirable. This multilayer configuration has been used to fabricate resonators leveraging the shear-horizontal (SH) mode in LT that have excellent Q and FOM [30,31,43].

In this work, we demonstrate a versatile fully passive wireless sensing system, designed to operate in the 902-928 MHz ISM band, leveraging high FOM piezoelectric resonators. Figure 1a depicts the selected backscatter interrogation mechanism. Figure 1b illustrates how high-FOM piezoelectric resonators result in larger reflected signal energy than traditional passive RFID chips, making them better suited for this application. We demonstrate the system’s frequency-coded sensing mechanism and the sensing system’s ability to wirelessly measure changes in humidity. Improving on previously reported inductively coupled capacitive moisture sensors printed on biodegradable substrates[11], we demonstrate the sensing system’s compatibility with sensor nodes fabricated using biodegradable substrates and conductors, such as the one shown in Figure 1c. Using this sensor node, we successfully measure change in relative humidity, at a distance 4x larger than previously reported using inductively coupled capacitive moisture sensors printed on the same biodegradable substrate[11] (Fig. 1d). Finally, we experimentally demonstrate a clear path to further increase the wireless interrogation range of the sensing system. This work is an important step towards the realization of fully passive, biodegradable, underground sensor nodes for precision agriculture systems.

## Results and Discussion

### Passive Wireless Sensing Using High-Performance Microacoustic Resonators

The passive wireless sensor node is made up of three components: a high-performance SAW microacoustic resonator connected in series with an RF capacitive sensor and an antenna, as illustrated in Figure 2a, where the microacoustic resonator is depicted using a modified Butterworth Van-Dyke (mBVD) equivalent circuit model[44]. This sensor node is a single port device and is designed to be interrogated by an RF transceiver. A schematic of the interrogation scheme is illustrated in Figure 1a. During the excitation phase, the interrogator transmits a finite duration RF tone to the sensor node. The sensor node antenna converts this tone into a voltage. This voltage drives a microacoustic resonator that stores energy in its mechanical vibrations. The excitation phase ends with the end of the tone, at which point the energy stored in the resonator’s vibrations is reconverted into electrical energy and reradiated by the sensor node antenna. The detection phase occurs when this reradiated signal (a decaying sinusoid) reaches the interrogator. This process is repeated at multiple frequencies. The maximal amount of energy reradiated by the sensor node occurs at its resonant frequency. Changes in sensor capacitance modulate the resonant frequency of the sensor node, enabling sensing applications.

This interrogation technique is similar to techniques used with passive RFID chips. However, when the quality factor of the sensor node is low, as is the case when using RFID chips, the decay time can be as short as tens of nanoseconds. These short decay times require sophisticated interrogators, limiting their use[45–47]. The high-Q of the microacoustic resonator overcomes this issue by enabling the sensor node to store more energy in a small volume. Thus, the signal reradiated by the sensor node outlasts and over powers ambient RF reflections caused by the interrogation phase[19]. Figure 1b illustrates the relationship between sensor node Q-factor and the reradiated signal energy and duration. From this simulation result, the critical importance of tank Q-factor in sensor node performance is highlighted. A sensor node with a quality factor of 100 will produce 100 times less reradiated energy than a sensor node with a Q of 1000. A further 3x improvement in Q leads to a 9x increase in signal energy. Furthermore, sensor sensitivity (or minimum detectable frequency shift $\Delta f_{min}$) improves with Q:

$$\Delta f_{min} = \frac{3\sqrt{3}f_0}{8 \cdot Q \cdot SNR_s} \tag{1}$$

where $f_0$ is the resonant frequency of the sensor node, and $SNR_s$ is the signal-to-noise ratio at the interrogator’s RF receiver, which itself is dependent on the sensor node Q-factor and its distance from the RF transceiver. See Supplementary Section 1 for a detailed analysis[19].

The black curve in Figure 2b shows a simulated output of the sensor node’s reradiated energy as a function of interrogation frequency when no sensing capacitor is present. The inclusion of a capacitive sensor ($C_v$ in Figure 2a) connected in series with the microacoustic resonator enables frequency-coded sensing. The addition of a small capacitance increases the resonant frequency of the sensor node. Subsequent increases in sensor capacitance cause the resonant frequency of the sensor node to decrease, as illustrated by the colored curves in Figure 2b.

The equivalent circuit model of the microacoustic resonator shown in Figure 2a allows for electrical modeling of the entire sensor node. Each electrical component of the resonator circuit model can be related to the resonator’s mechanical properties. Detailed information on microacoustic resonator equivalent circuit modeling is provided in Supplementary Section 2. Using this model, the resonant frequency of the sensor node for a given sensor capacitance ($C_v$) can be approximated by the following relationship:

$$f_0 \sim \frac{1}{2\pi\sqrt{L_m C_0 \left(\frac{C_v}{C_v/K^2 + C_0}\right)}} \tag{2}$$

Any subsequent change in sensor capacitance will cause the resonant frequency of the sensor node to shift to $f_0$’:

$$f_0' \sim \frac{1}{2\pi \sqrt{L_m C_0 \left( \frac{(C_v + \Delta C_v)}{(C_v + \Delta C_v)/K^2 + C_0} \right)}} \tag{3}$$

From Equations 2 and 3, a resonator with a larger $K^2$ will result in a larger change in sensor resonant frequency for a given change in sensor capacitance ($\Delta C_v$). The relationship between capacitive sensor value and sensor node resonant frequency is illustrated in Figure 2c for a resonator with a $Q = 3000$, $K^2 = 7\,\%$ and $f_s = 905$ MHz. Passive wireless sensor nodes leveraging high-performance microacoustic resonators must use resonators with high-Q to enable long range readout and high $K^2$ to enable frequency-coded sensing. Another important consideration is the loss generated by the capacitive sensor, as it will impact the quality factor of the sensor node. This relationship is dictated by the following equation:

$$Q_{node} = \frac{1}{R_s + R_m + R_v} \cdot \sqrt{\frac{L_m (C_m + C_v)}{C_m C_v}} \tag{4}$$

where $R_v$ is the series resistance of the capacitive sensor, $C_v$. Figure 2d illustrates this relationship for a resonator with a $Q = 3000$ connected to a capacitive sensor with $C_v = 1$ pF. The sensor node quality factor decreases to 2000 when $R_v = 0.825\ \Omega$, and drops to 500 when $R_v = 8\ \Omega$. Previously reported screen-printed capacitive moisture sensors on a biodegradable substrate were shown to have series resistance less than 2 $\Omega$, making them well suited for integration with a microacoustic resonator[48,49].

## State-of-the-art SH-SAW Microacoustic Resonator

A multilayer substrate was selected to optimize resonator FOM for the 902-928 MHz frequency band with a detailed analysis provided in Supplementary Section 3. Resonator dimensions were selected for optimal integration with the sensor node antenna[49]. The resonator design was optimized to minimize the presence of spurious modes. Spurious modes are unwanted vibration modes that occur near the resonant frequency of the sensor node. These unwanted vibrations are detrimental to sensor performance, as they decouple energy from the main resonator mode and alter the relationship between sensor capacitance and resonant frequency. Numerous design strategies exist to suppress these spurious modes[50–53]. Here, the resonator active area is tilted to suppress transverse harmonics[53]. Details on methods for spurious mode suppression are provided in Supplementary Section 4. Furthermore, to obtain the desired resonator impedance, two tilted active areas were placed in series. An optical microscope image of a fabricated SH-SAW resonator is shown in Figure 3a and 3b.

The electrical performance of a fabricated SH-SAW resonator is shown in Figure 3c. The resonator measurement was fit to a mBVD model using Keysight Advanced Design System. The resonator admittance response is free of spurious modes. From the measurement, the resonator $f_s$ is 912.2 MHz, near the center of the ISM band. At its resonant frequency, the resonator has a measured $Q_s$ of 1710, and a fit $K^2$ of 7.27% indicating that the fabricated resonator has state-of-the-art performance for SH-SAW devices fabricated on multilayer substrates[30,41,43,53–56]. Supplementary Section 5 provides further discussion of the resonator’s performance metrics. The resonator’s $R_{min}$ of 1.3 Ω enables easy integration into a sensor node.

Figure 3d illustrates the resonant frequency of a SH-SAW resonator as a function of temperature. From these measurements, the TCF of the fabricated resonators is extracted, and found to be 9.82 ppm/°C. Thus, the resonant frequency of the resonator should remain quite stable at temperatures up to 50°C, limiting non-sensor related frequency shifts, and making it well suited for passive wireless sensing in agricultural fields. To further improve TCF, future resonators should be fabricated on a layer stack with slightly thinner $SiO_2$[40].

## Wireless Demonstration of Sensing Platform Using High-Performance Microacoustic Resonators

A wireless sensor node composed of a meander planar dipole antenna, a SH-SAW resonator ($f_s$ = 896.65 MHz, $Q_s$ = 1200 and $K^2$ = 6.68%) and a surface mount capacitor (used as a placeholder for the capacitive moisture sensor) is designed and fabricated on an FR-4 substrate, as illustrated in Figure 4a. The antenna dimensions are selected to optimize performance with the SH-SAW resonator[49].

The sensor node is placed in a measurement chamber designed to minimize reflected RF energy and placed 30 cm away from the RF transceiver, as illustrated in Supplementary Section 6. The interrogating RF transceiver is described in Supplementary Section 7. The sensor is interrogated with a 0.5 pF capacitor and the measurement is repeated with a 0.2 pF capacitor. Figure 4b shows the normalized reradiated energy at the receiver as a function of frequency for both capacitance values. Peak reradiated energy occurs at 903.1 MHz with the 0.2 pF capacitor and drops to 900.3 MHz with the 0.5 pF capacitor. To confirm the accuracy of the far-field measurements, the sensor nodes are measured in the reactive near-field. A meander antenna is connected to a vector network analyzer (VNA), and the sensor node is placed 3 cm away, coupling with the interrogating antenna most significantly at the sensor node’s resonant frequency[45] as detailed in Supplementary Section 6. The resulting $S_{11}$ measurements are shown in Figure 4b. For both capacitance values, peak reradiated energy occurs at the near-field $S_{11}$ minima, confirming the accuracy of the far-field measurement technique for remotely and passively measuring capacitive sensors.

To further characterize the behavior of the sensor node at longer range, another sensor node is fabricated using a resonator with $f_s$ = 914.93 MHz, $Q_s$ = 1660 and $K^2$ = 7.2%. The sensor node is placed 60 cm from the transceiver and interrogated at multiple frequencies. The experiment is repeated a total of three times using surface mount capacitors with values of 1, 1.5, and 2 pF. The normalized reradiated energy at the interrogator as a function of frequency for each capacitance value are shown in Figure 4d. The resonant frequency of the wireless sensor node decreases with increasing capacitance, as expected. At 1 pF, $f_s$ ≈ 920.4 MHz, at 1.5 pF it decreases to ≈ 915.8 MHz, and further decreases to 912.5 MHz when the capacitance is increased to 2 pF. The measured non-linear relationship between capacitance and resonant frequency is expected, as illustrated in Figure 2c. Additionally, as the capacitance increases, the bandwidth of the reradiated energy peak increases. This is caused by the sensor node Q-factor decreasing with increasing sensor node capacitance, as outlined by Equation 4. These measurements confirm that the sensor node behaves as predicted by theoretical analysis. To further evaluate the performance of the sensor node, a model is built. A discussion on the model accuracy and its agreement with the measurements can be found in Supplementary Section 8.

## Wireless Sensing of Relative Humidity

A wireless humidity sensor node is assembled. The sensor node is composed of an FR-4 substrate with a meander planar dipole antenna, a bonded SH-SAW resonator ($f_s$ = 899.93 MHz, $Q_s$ = 1267 and $K^2$ = 7.25%) and a capacitive moisture sensor, as illustrated in Figure 4e. A 0.4 pF[48,57] capacitor is printed using conductive silver ink on a biodegradable substrate and monitors the changing dielectric constant of paper with moisture absorption. The sensor node is placed in a small humidity chamber and interrogated 60 cm away from the interrogating transceiver. Figure 4f shows the normalized reradiated energy as a function of frequency for 3 separate relative humidity (RH) values. At 40% RH, the sensor node resonates at 910.5 MHz. When RH is increased to 60% the frequency drops to 909.3 MHz and further drops to 907.3 MHz when RH is increased to 85%. This confirms that the sensing system is capable of wirelessly measuring changes in relative humidity. The capacitive sensor has been thoroughly characterized, and its capacitance is shown to increase by 5% from 40% to 60% RH and by 15% from 60% to 85% RH[48], which causes the larger shift in resonant frequency between 60% and 85% RH. A discussion on sensor node modeling can be found in Supplementary Section 8.

## Mostly Biodegradable Wireless Humidity Sensor

As touched upon in the introduction, the sustainable scaling of precision agriculture systems depends on the development of biodegradable passive wireless sensors. To demonstrate the system’s compatibility with biodegradable materials, a mostly biodegradable wireless moisture sensor node is assembled. A SH-SAW resonator ($f_s$ = 900.07 MHz, $Q_s$ = 1551 and $K^2$ = 7.25%) is flip chip bonded to a moisture responsive biodegradable substrate on which a capacitive moisture sensor is printed, and a planar Cu-foil meander dipole is adhered, as seen in Figure 1c.

To evaluate the sensor node’s ability to measure changes in relative humidity, it is placed in a small humidity chamber and interrogated 36 cm away from the interrogating transceiver under two RH conditions. The normalized reradiated energy as a function of frequency for both RH conditions is shown in Figure 1d. When RH increases from 40% to 70%, the resonant frequency of the biodegradable sensor node decreases from 915.2 MHz to 914.3 MHz, demonstrating the sensor node’s ability to measure changes in humidity and moisture. To the best of our knowledge, this is the first demonstration of far-field wireless sensing of a biodegradable moisture sensor within a commercially exploitable unlicensed band. A discussion on sensor node modelling can be found in Supplementary Section 8.

## Extending Interrogation Range

Figure 5a shows the reradiated energy over frequency of a sensor node with a 1 pF surface mount capacitor at three different interrogation ranges. When the sensor node is interrogated at 60 cm, the signal to noise ratio (SNR) of the reradiated energy is approximately 5.5. When the interrogation distance is increased to 90 cm, the SNR drops to just above 2. The sensor node approaches maximum interrogation range at 1 m, at which point the signal SNR is approximately 1.5. From Figure 1c, the sensor node signal duration increases linearly with Q and its energy grows with the square of Q. Thus, small gains in sensor node Q should increase its useful interrogation range.

To confirm the increases in interrogation range achievable with larger Q-factors, a commercial SAW resonator designed to operate near 916.5 MHz is wirelessly interrogated. While this resonator (RFMI RO3144E, Q = 6400, $K^2$ = 0.1%) has a larger Q larger than the SH-SAW resonators reported above, its $K^2$ is 70x smaller, making it unsuitable for sensing applications. The commercial resonator is connected to a printed circuit board (PCB) and commercial dipole antenna and interrogated 6 m away from the transceiver. Figure 5b shows the reradiated energy of the commercial SAW as a function of frequency overlaid with the PCB’s $S_{11}$ response. The reradiated energy reaches a peak at 916.6 MHz which corresponds to the measured $S_{11}$ minima. This confirms that larger interrogation ranges can readily be obtained by increasing the sensor node quality factor. To achieve longer range sensing, the Q-factor of the in-house SH-SAW devices should be increased. This is possible by fine tuning the material stack to further optimize it for the 900 MHz ISM band as discussed in Supplementary Section 9.

The interrogation range of the sensor system can be further increased through improvements to the RF interrogator. The current interrogator relies on a National Instruments B200mini software defined radio with a noise figure of 8 dB. Moving towards a more specialized RF transceiver with lower noise figure would also increase the interrogation range of the system as discussed in Supplementary Section 1.

## Conclusion

In this work, we presented a sensing system leveraging high-Q, SH-SAW resonators. We illustrated the importance of high Q-factor for the sensor system’s operation and outlined how the system wirelessly interrogates capacitive sensors. State-of-the-art LT SH-SAW resonators are fabricated on a multilayer stack. By integrating the resonators with an antenna and surface mount capacitor, the sensor node is shown to shift in frequency as a function of capacitance, making the demonstrated technique well suited for readout of a wide variety of capacitive sensors. We demonstrated that the resonant frequency of the sensor node can be identified using a far-field time-gated measurement. We showed that resonators integrated with a capacitive moisture sensor shift their resonant frequency with RH. We demonstrated that the wireless sensor node can be fabricated using biodegradable substrates and conductors. We showed that the biodegradable sensor node’s resonant frequency can be measured wirelessly and varies with RH. Finally, we outlined the interrogation range limitations based on the Q of the SH-SAW resonators. Using a commercial SAW resonator, we demonstrated that higher Q-factor resonators enable longer range interrogation, providing motivation for future research.

Using this commercial SAW resonator, we demonstrated wireless interrogation at distances up to 6 m, further than the bulk of current passive sensing solutions. The sensing system presented in this work is compatible with a wide range of sensors. Future research to add identification codes specific to each sensor node will allow higher density sensor deployments where many sensor nodes can operate simultaneously within the interrogator range, thereby broadening the number of addressable applications. The sensing system and sensor nodes presented in this work are an important step towards the development of long-range, biodegradable, passive wireless sensors for precision agriculture applications.

## Methods

### *Resonator Fabrication*

SH-SAW resonators were fabricated using a standard liftoff process on a multilayer wafer (42YX-LT / $SiO_2$ / SiC) purchased from NanoLN. The active areas were patterned through electron beam lithography using a Raith EBPG5200+. Electrodes (10nm Pt/10nm Ti/170nm Cu/10nm Ti) were deposited using a Kurt J. Lesker electron-beam evaporator. Some resonators went through an additional liftoff process to enable flip chip bonding with solder balls. Pads were patterned using a DMO MicroWriter ML3 Pro and sputter deposited (200nm Au / 10nmTi) using a Denton Explorer14 Magnetron Sputterer.

### *Resonator Electrical Measurements*

Resonators were measured in a Cascade Microsystems manual probe station using GSG-250 probes and a Keysight P9374A VNA. The VNA was calibrated using a short-open-load-through (SOLT) method on a standardized calibration set. To measure the resonators at different temperatures, they were placed on a thermoelectric coupler (TEC) on the probe station chuck. The TEC voltage was gradually increased to heat the resonators. To make sure the resonators were at the expected temperature, they were left to heat up for 10 minutes before being measured. A laser infrared thermometer (Extech IR400) was used to measure the TEC temperature.

### *FR-4 Sensor Node Assembly*

For the sensor node made with SMD capacitors, the resonator die was flip chip bonded (Tresky T-5300) to the PCB using solder balls. When no surface mount components were present, the resonator was flip chip bonded (Finetech Pico 2) to the PCB using isotropic silver epoxy (MG Chemicals 9410). The capacitive soil moisture sensor[48] was placed on the PCB, and adhesive copper tape was used to secure the sensor to the PCB and provide initial electrical contact. Silver paint (Ted Pella, 16062-15) was used at the edges of the copper tape to minimize contact resistance.

### *Biodegradable Sensor Node Fabrication*

The biodegradable substrate was prepared by coating cellulose nanofibrils onto cardstock[48]. Copper ink (Copprint, LF360) was screen printed on the biodegradable substrate using an HMI MSP-485 screen printer (Hary Manufacturing Inc.) to form the capacitive sensor and resonator electrical bond pads. The antenna was patterned (Cricut Maker) in adhesive copper foil and transferred to the biodegradable substrate. Silver paint (Ted Pella, 16062-15) was used to limit contact resistance between the antenna and the screen-printed features. Finally, the resonator was flip chip bonded (Finetech Pico 2) to the biodegradable substrate using isotropic silver epoxy (MG Chemicals 9410)[58].

### *Humidity Measurement Method*

To measure the sensor node response to relative humidity, an airtight plastic box was modified to allow the introduction of humid air on one side of the chamber, with a hole on the opposite side of the chamber to evacuate excess humid air from the chamber. A cool mist humidifier fit with tubing was used to generate humid air. The humidifier was controlled using a humidity controller (Inkbird IHC-200). The sensor node under test was allowed to reach steady state for 20 minutes[48,57] before being wirelessly interrogated.

## Funding

This work was primarily supported by the IoT4Ag Engineering Research Center funded by the National Science Foundation (NSF) under NSF Award Number EEC-1941529. This work was carried out in part at the Singh Center for Nanotechnology, part of the National Nanotechnology Coordinated Infrastructure Program, which is supported by NNCI-2025608.

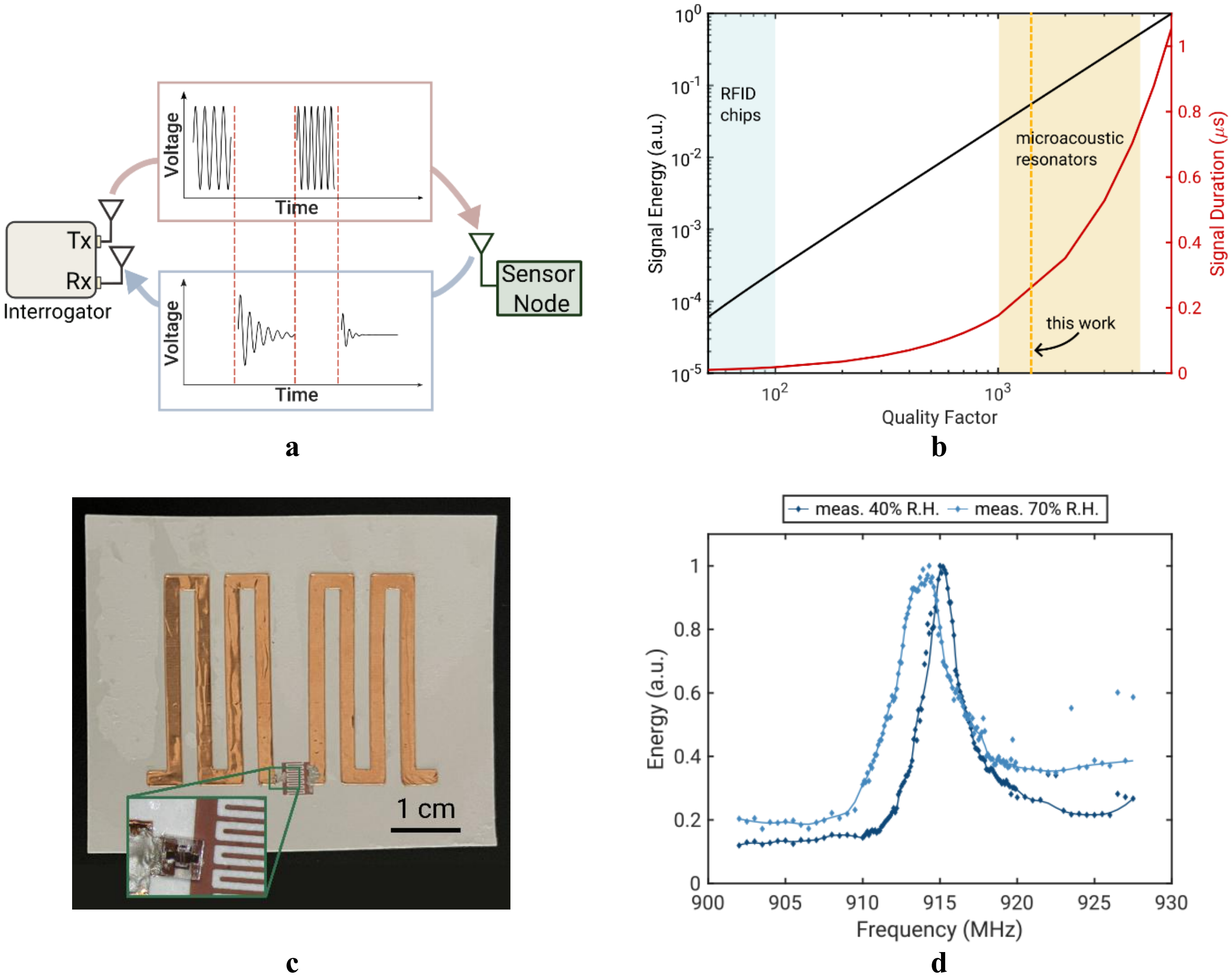

**Figure 1. Passive wireless sensing of relative humidity at extended range.** **a**, Interrogation mechanism schematic. The transceiver sends a series of finite duration tones to the sensor node. The energy is stored in the sensor node until it is reradiated as a decaying sinusoid. **b,** Signal duration and energy as a function of the sensor node’s resonator quality factor for a resonator with a $K^2 = 7\ \%$ and a $C_0 = 1$ pF. The zone in blue represents typical quality factors for commercial RFID chips. **c**, Biodegradable wireless sensor node. A capacitive moisture sensor is printed on a moisture responsive biodegradable substrate. The resonator is bonded to the printed traces and a copper foil antenna is connected to it. **d,** Reradiated energy as a function of frequency for the biodegradable sensor node interrogated at 36 cm under two different RH environments.

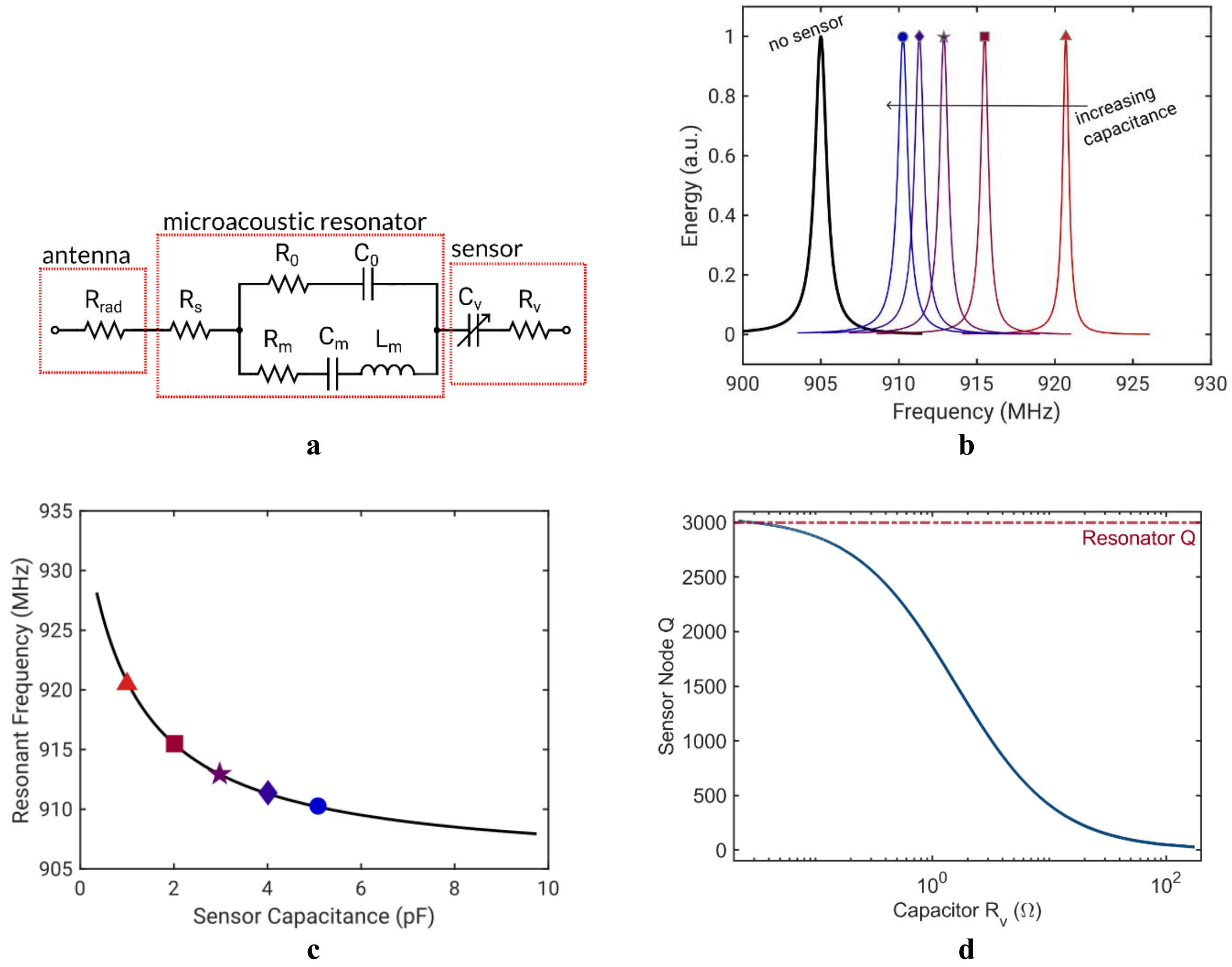

**Figure 2. Passive wireless sensing using high-performance microacoustic resonators.** **a,** Equivalent circuit model of the sensor node, composed of the antenna radiation resistance ($R_{rad}$), the modified Butterworth Van-Dyke model of the resonator, and a capacitive sensor illustrated as a variable capacitor ($C_v$) with series resistance ($R_v$). **b,** Reradiated energy as a function of frequency for a sensor node with resonator Q = 3000, $K^2$ = 7 % and $C_0$ = 1 pF when (black) there is only a resonator and an antenna, and (red to blue) a resonator, antenna and a capacitive sensor with increasing capacitance. **c,** Resonant frequency of a sensor node as a function of capacitive sensor value. **d,** Impact of capacitive sensor series resistance on overall sensor node quality factor for a resonator with Q = 3000.

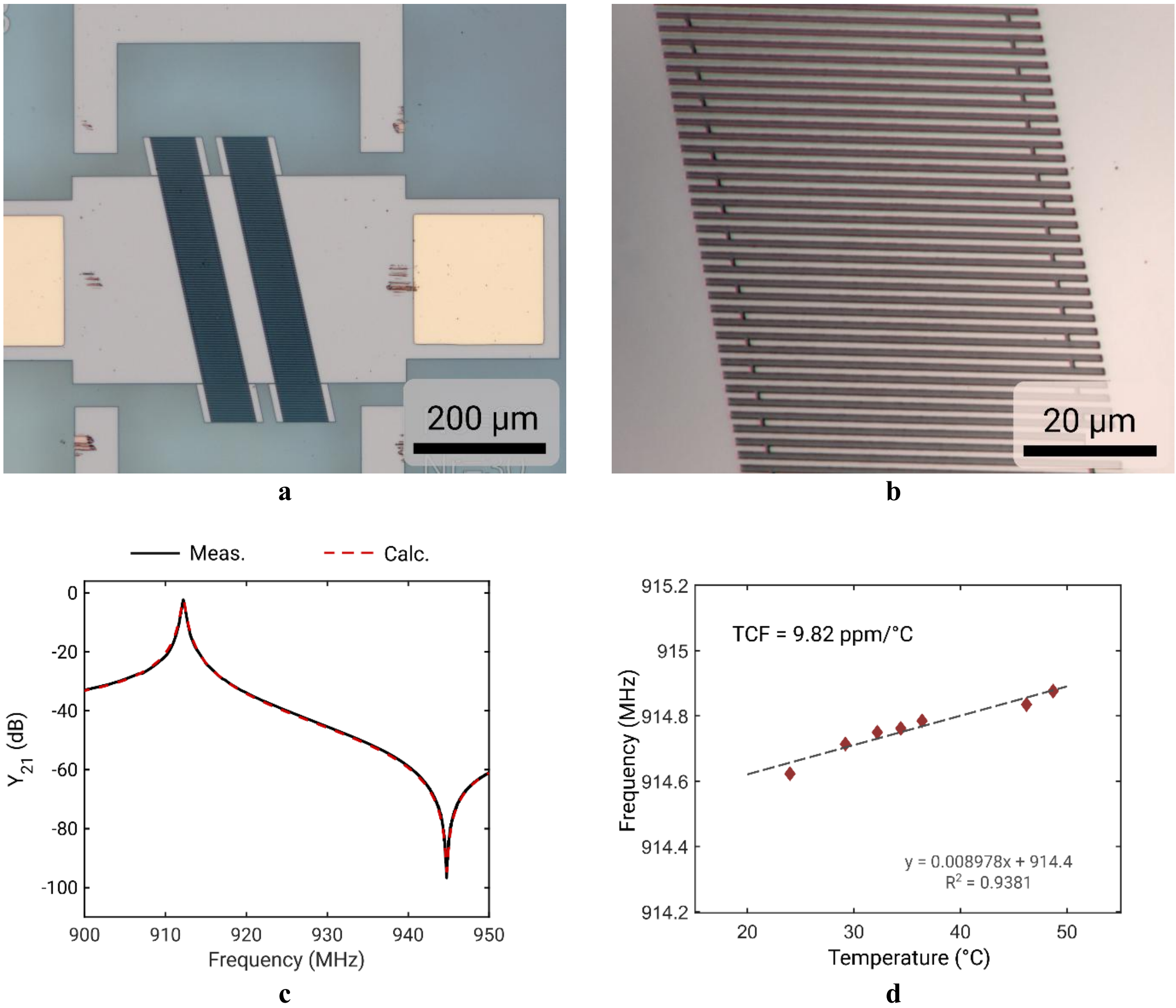

**Figure 3. State-of-the-art SH-SAW resonator.** **a,** Optical microscope image of a SH-SAW resonator with two tilted active areas in series for spurious mode suppression and smaller resonator capacitance. **b,** Optical microscope image of one of the resonator’s active areas. **c,** Admittance of the measured SH-SAW resonator overlayed with the admittance of its mBVD model fit. **d,** Resonant frequency of a microacoustic resonator at 7 different temperatures and the extracted linear fit.

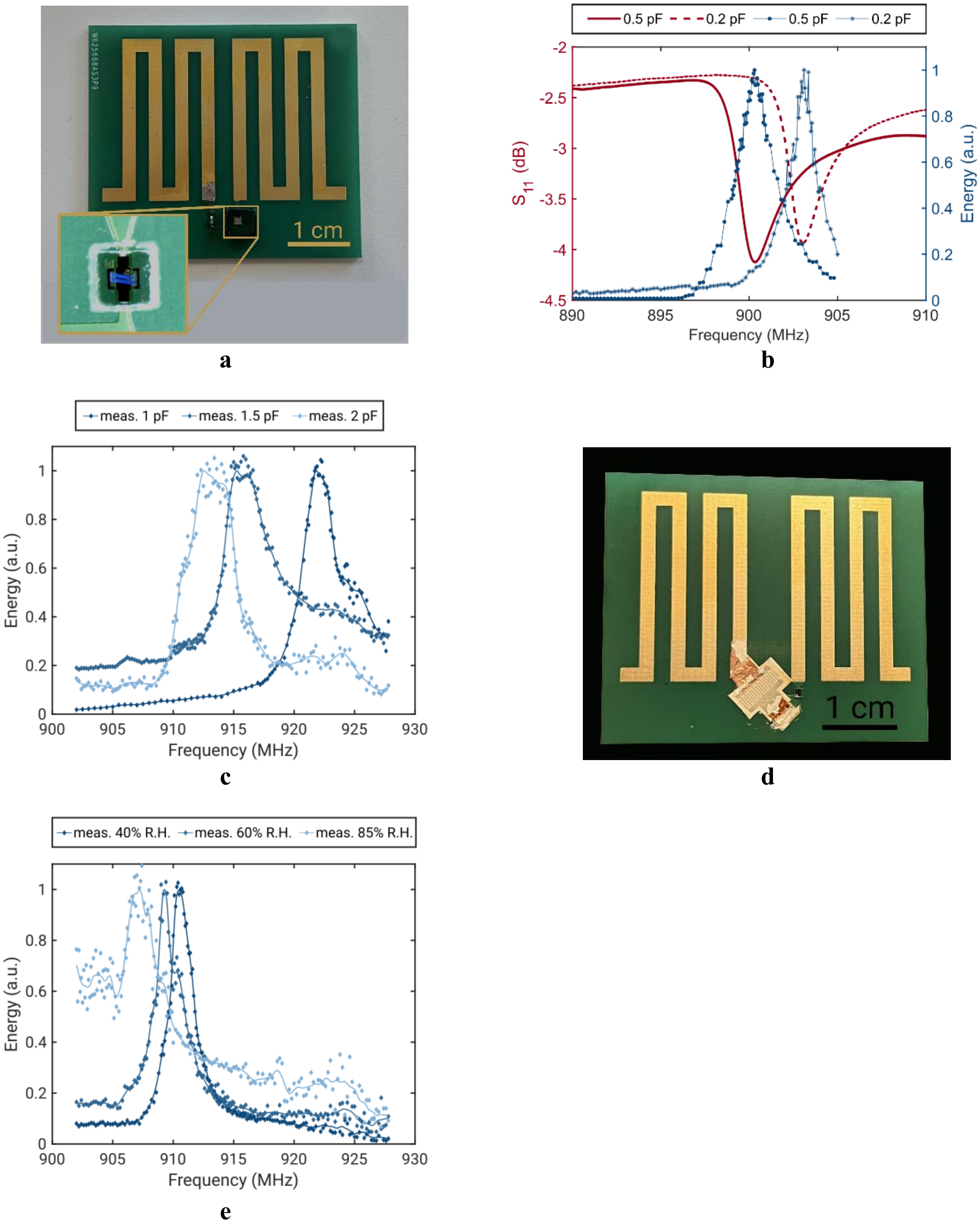

**Figure 4. Time-gated interrogation of a wireless sensor node. a,** Wireless sensor node on an FR-4 substrate. Surface mount capacitors are used in place of a capacitive sensor. **b,** (blue) Reradiated energy as a function of frequency for a sensor node interrogated at 30 cm. (pink) $S_{11}$ response of the VNA when the sensor node is placed 1 cm away from an antenna connected to the VNA. The sensor node was measured both with a 0.2 pF and a 0.5 pF surface mount capacitor as a stand-in for a capactive sensor. **c,** Reradiated energy as a function of frequency for a sensor node interrogated at 60 cm with three different capacitors as a stand-in for a capacitive sensor. **d,** Wireless sensor node on an FR-4 substrate. A biodegradable capacitive moisture sensor is connected in series between the antenna and resonator using copper tape and silver paint. **e,** Reradiated energy as a function of frequency for the FR-4 sensor node interrogated at 60 cm under three different RH conditions.

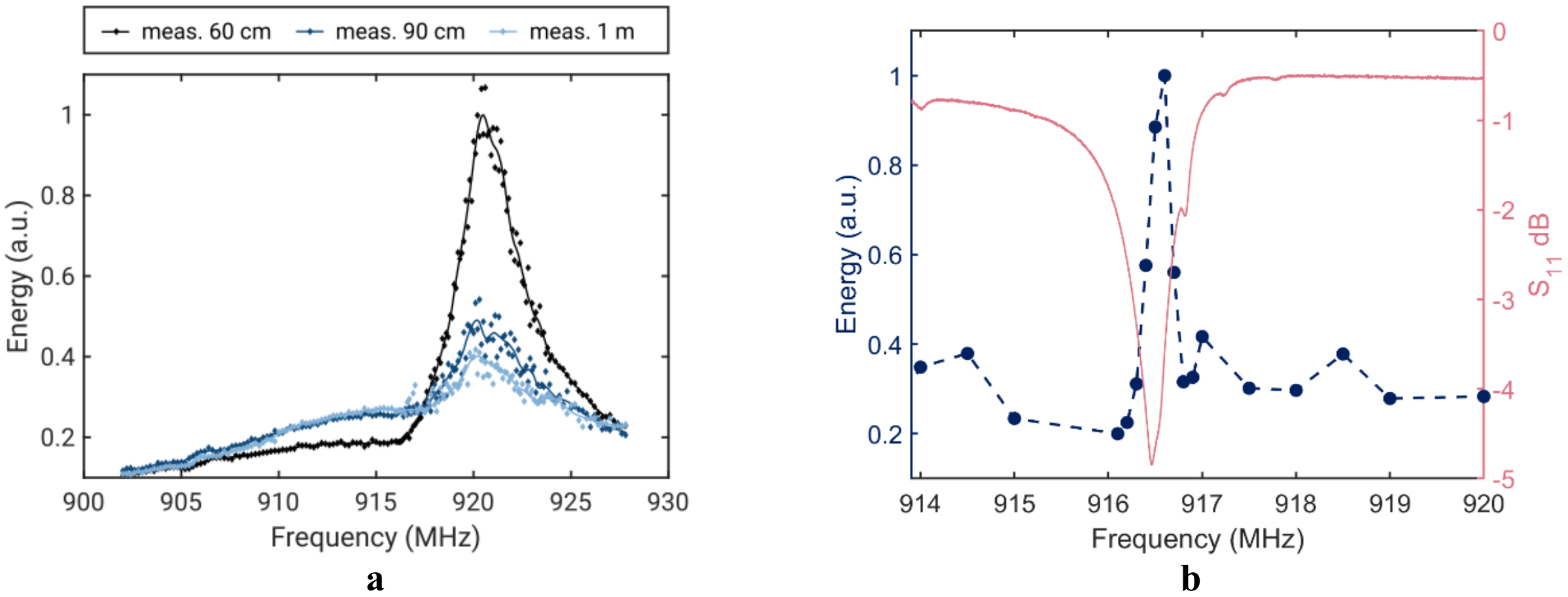

**Figure 5. Extending the sensor node interrogation range. a,** Reradiated energy as a function of frequency for the sensor node with a 1 pF surface mount capacitor at three different interrogation ranges. **b,** (blue) Reradiated energy as a function of frequency for a commercial SAW resonator and commercial dipole antenna interrogated at 6 m. (pink) $S_{11}$ response of the commercial SAW resonator.

---

# Supplementary Information

## S1 Resonator quality factor and interrogation range

Friis's transmission equation links transmitted and received power for a given communication distance (R). For round-trip communication links this equation is:

$$\frac{P_r}{P_t} = G_t^2 G_t^2 \left(\frac{\lambda}{4\pi R}\right)^4 \tag{1}$$

where $\lambda$ is the wavelength of the signal, $P_t$ is the transmitted power, $P_r$ the received power, $G_t$ the transmitter antenna gain, $G_r$ the receiver antenna gain and R the distance between the receiver and the transmitter[1].

To apply Friis’s transmission equation to the sensor system, an additional parameter, $D\Gamma$, must be included to capture energy loss both at the sensor node and from interrogation duty cycle[2]. Therefore, Equation 1 becomes:

$$P_r = G_t^2 G_t^2 \left(\frac{\lambda}{4\pi R}\right)^4 P_t \cdot \mathrm{D}\Gamma, \tag{2}$$

where $D\Gamma$ is unitless, has a value between 0 and 1, and is proportional to sensor node Q. From Equation 2, at a given interrogation distance R, larger $D\Gamma$ leads to larger signal power at the receiver and, because the receiver has a constant noise floor, larger SNR at the receiver. Thus, at a given interrogation range, SNR improves with Q.

## S2 Equivalent circuit modeling of microacoustic resonators

Piezoelectric resonators are actuated using an RF electrical signal, selected in concert with resonator dimensions to induce resonant mechanical vibrations. For ease of analysis, an equivalent circuit model, the modified Butterworth Van Dyke (mBVD) model[3], is used to describe the performance of a microacoustic resonator, shown in Figure 2a. $R_s$ and $C_0$ are the electrical properties of the resonator, with the former representing the electrical losses of the resonator and the latter its physical capacitance. $R_0$ captures the dielectric losses that occur in the piezoelectric material. The remaining components of the circuit model the mechanical properties of the resonator. $C_m$ models the stiffness of the resonator, $L_m$ its mass, and $R_m$ its mechanical dissipation. Microacoustic resonator performance is defined by its quality factor, Q, and its electromechanical coupling coefficient, $K^2$. The Q describes how efficiently a resonator can store energy with respect to the energy it dissipates, while the electromechanical coupling coefficient describes how efficiently electrical energy is converted into mechanical energy and vice-versa. The $K^2$ of the resonator can be calculated from the mBVD model using the following equation:

$$K^2 = \frac{U_M}{U_E} = \frac{f_p^2 - f_s^2}{f_s^2} = \frac{C_m}{C_0}, \tag{3}$$

where $U_M$ and $U_E$ are the mechanical and electrical stored energy of the resonator, $f_s$ is the series resonance of the resonator and $f_p$ its parallel resonance, described below. From Figure 2a, an impedance minimum occurs when the mechanical branch is at resonance. This is the series resonance $f_s$ and is defined as:

$$f_s = \frac{1}{2\pi\sqrt{L_m C_m}} \tag{4}$$

An impedance maximum occurs when both the mechanical and electrical branch of the model resonate. This parallel resonance $f_p$ occurs when:

$$f_p = \frac{1}{2\pi\sqrt{L_m \frac{C_m C_0}{C_m + C_0}}}. \tag{5}$$

## S3 Resonator Layer Stack Selection

A multilayer substrate was designed for optimal performance of a SH-SAW resonator at 900 MHz using COMSOL Multiphysics. 1μm of 42-YX LT was selected as the piezoelectric layer, with 1 μm of $SiO_2$ between the piezoelectric material and the SiC substrate to achieve higher acoustic confinement and reduce the resonator temperature coefficient of frequency (TCF).

## S4 Impact of Spurious Modes on Sensor Node Performance

A spurious mode is an undesirable vibration mode that resonates near the acoustic mode the resonator is designed to excite. Supplementary Figure 1a shows the admittance profile of a resonator with multiple spurious modes and its spur-free equivalent circuit model response. Supplementary Figure 1b and c illustrate the impact of a spurious mode on the sensor node's performance. Supplementary Figure 1b shows the admittance of a measured microacoustic resonator connected in series, in simulation using Keysight Advanced Design System (ADS), with 3 different capacitors. When $C_v$ increases from 2.5 pF to 4.5 pF, the $f_0$ of the sensor node crosses the operating frequency of a spurious mode. At $C_v$= 3.5 pF, the sensor node $f_0$ is pulled close to the spurious mode. This spurious mode is coupling mechanical energy away from the main mode and makes the resonant frequency impossible to identify. Supplementary Figure 1c shows the spur-free equivalent circuit model of the measured resonator connected in series with the same 3 capacitance values. Here, the resonant frequency of the sensor node is easily identifiable for all values of $C_v$. Therefore, the presence of spurious modes negatively impacts the sensor node performance by not only distorting the relationship between $f_0$ and sensor capacitance near the spurious mode, but also by diminishing the Q of the sensor node when it operates near the spurious mode. Thus, to successfully leverage high-FOM microacoustic resonators for frequency-coded wireless sensing in a reliable manner, it is essential to minimize the presence of spurious modes between the resonator $f_s$ and $f_p$.

Careful selection of the material stack and electrode pair numbers will suppress undesired vibration modes[4]. Spurious modes that do not stem from other modes are caused by transverse harmonics of the targeted mode[5,6]. Transverse harmonic modes are caused by the presence of a transverse component in the excited mode. These spurious modes can be suppressed by modulating the shape of the resonator active area[6–8]. However, these techniques decrease the $K^2$ and Q of the resulting resonator. By assessing the direction in which power flows through the active area, the edges of the active area can be modified to run parallel to the flow of power, eliminating the transverse component without impacting the $K^2$ of the resonator[9,10]. This can be accomplished by shifting the edge of the active area slightly, resulting in a tilted device, where the electrode angle remains unchanged. A schematic of what a tilted device looks like is shown in Supplementary Figure 1d.

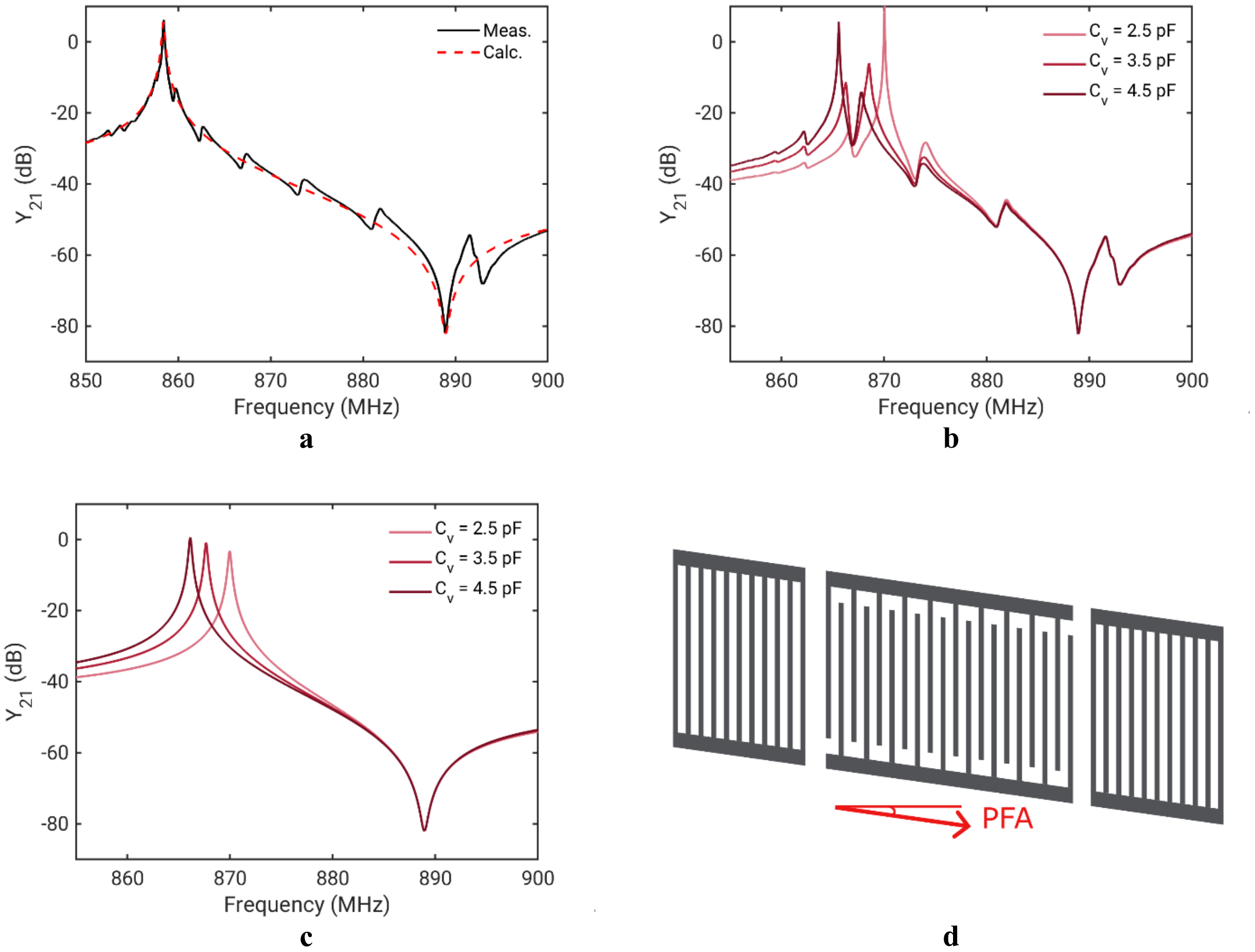

**Supplementary Figure 1. Impact of spurious modes on sensor node performance. a,** Admittance response of a resonator with transvers harmonic spurious modes and its spur-free mBVD model fit. **b,** Admittance response of the resonator with transverse spurs when connected in series with a capacitor at 3 different capacitance values. **c,** Admittance response of the spur-free mBVD model of the resonator when connected in series with a capacitor at the same 3 capacitance values as in b. **d, S**chematic of a tilted resonator for spurious mode suppression. The power flow angle (PFA) of the resonator sets the resonator tilt.

## S5 State-of-the-art SH-SAW Microacoustic Resonator Quality Factor

The quality factor of a microacoustic resonator can be calculated from its measured frequency response. The recorded scattering (S) parameters are converted into admittance (Y) parameters. From there, the Q factor at $f_s$ is defined as

$$Q_s = \frac{f_s}{\Delta f} \tag{6}$$

where $\Delta f$ is the bandwidth at which the resonator admittance remains within 3 dB of its value at $f_s$. The same technique can be used to calculate $Q_p$, the quality factor of the resonator at $f_p$.

The quality factor of a resonator at frequencies near $f_s$ and $f_p$ can be determined by calculating its Bode-Q using the following equation:

$$Q_{bode} = \omega \cdot \left|\frac{dS_{11}}{d\omega}\right| \cdot \frac{1}{1 - |S_{11}|^2} \tag{7}$$

where $\omega$ is angular frequency and $dS_{11}/d\omega$ is the group delay of the resonator[11]. High Bode-Q above $f_s$ is important for sensor node performance. Changes in sensor capacitance cause the resonant frequency of the sensor node to vary. This forces the resonator to operate at frequencies above its natural $f_s$. Large Bode-Q values above $f_s$ ensure that the sensor node is continuously operating in a high-Q regime.

To accurately calculate a resonator Bode-Q, it must first be fit to an mBVD model, and then the terminal impedance used to calculate the Bode-Q must be modified to ensure that the resonator frequency response is centered on a Smith chart[11].

Supplementary Figure 2a shows the Bode-Q of the resonator presented in the main paper. For the resonator, $Q_{max} = 4992$ is near the resonator anti-resonance. Additionally, the minimum Q-factor between $f_s$ and $f_p$ occurs at $f_s$. Thus, the resonator is well suited for integration into a sensor node, as it will maintain a high Q-factor when placed in series with a capacitive sensor.

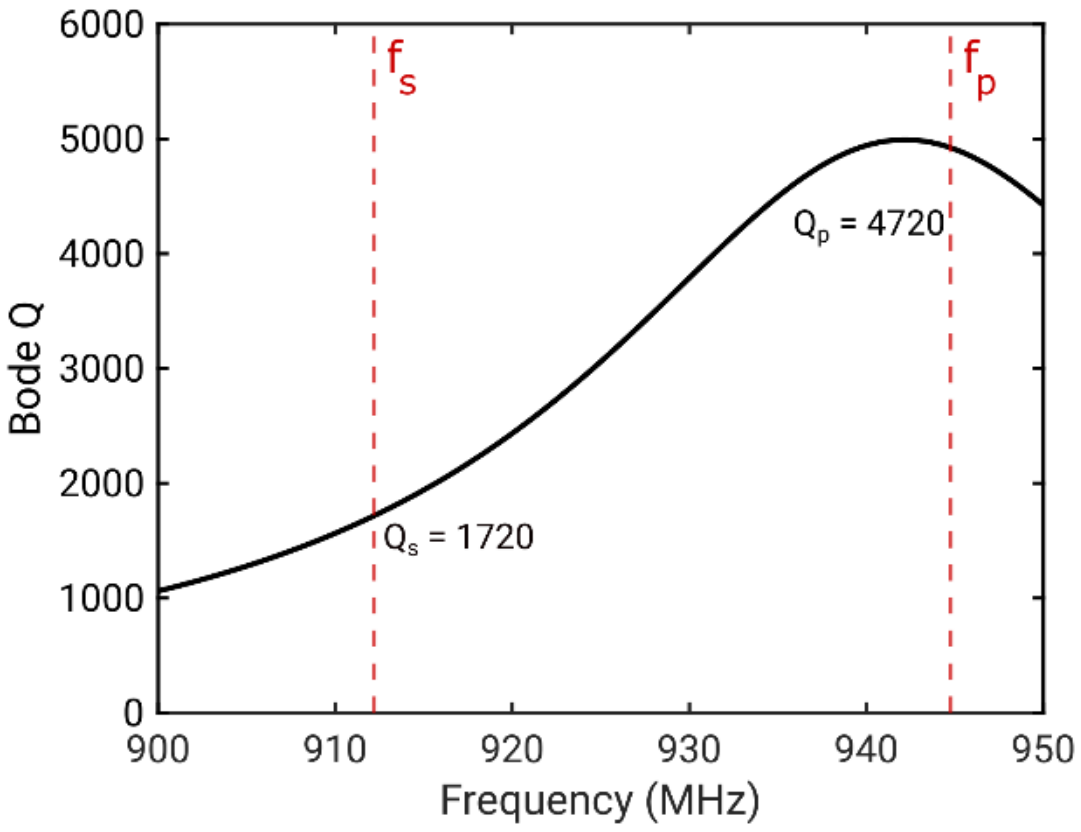

**Supplementary Figure 2.** Bode-Q calculated from the mBVD model of the resonator presented in the Section titled “State-of-the-art SH-SAW Microacoustic Resonator”.

Supplementary Table 1 compares the performance of this SH-SAW resonator with other reported SH-SAW resonators fabricated using multi-layer substrates operating at similar frequencies. From this Table, both the fabricated resonator $Q_s$ and $Q_{max}$ are shown to be comparable to the reported performance of other state-of-the-art LT SH-SAW devices.

**Supplementary Table 1**. Comparison of Multilayer SH-SAW Resonators

| Reference | Substrate | Spur Suppression | $f_s$ (MHz) | $K^2$ (%) | $Q_s$ | $Q_{max}$ |
| --- | --- | --- | --- | --- | --- | --- |
| Yin et al[12] | LT/SiO2/Si | Y | ~1800 | 6.7 | 1700 | 2200 |
| Inoue and Solal[13] | LT/Sapphire | Y | ~970 | 8.4 | ~1500 | 7000 |
| Li et al[14] | LT/SiO2/SiC | Y | ~960 | 12 | ~1200 | 3521 |
| Iwamoto et al[15] | LT/SiO2/Si | Y | ~1910 | 7.4 | ~1200 | ~4000 |
| Zhang et al[16] | LT/SiC | N | 1160 | 6 | - | ~5000 |
| Wu et al[17] | LT/SiO2/SiC | N | 968 | 11.2 | ~1220 | ~3400 |
| Zhang et al[18] | LT/SiC | N | 1190 | 4.8 | ~1500 | ~3000 |
| **This Work** | **LT/SiO2/SiC** | **Y** | **912** | **7.3** | **1720** | **4992** |

## S6 Wireless Measurement Setup

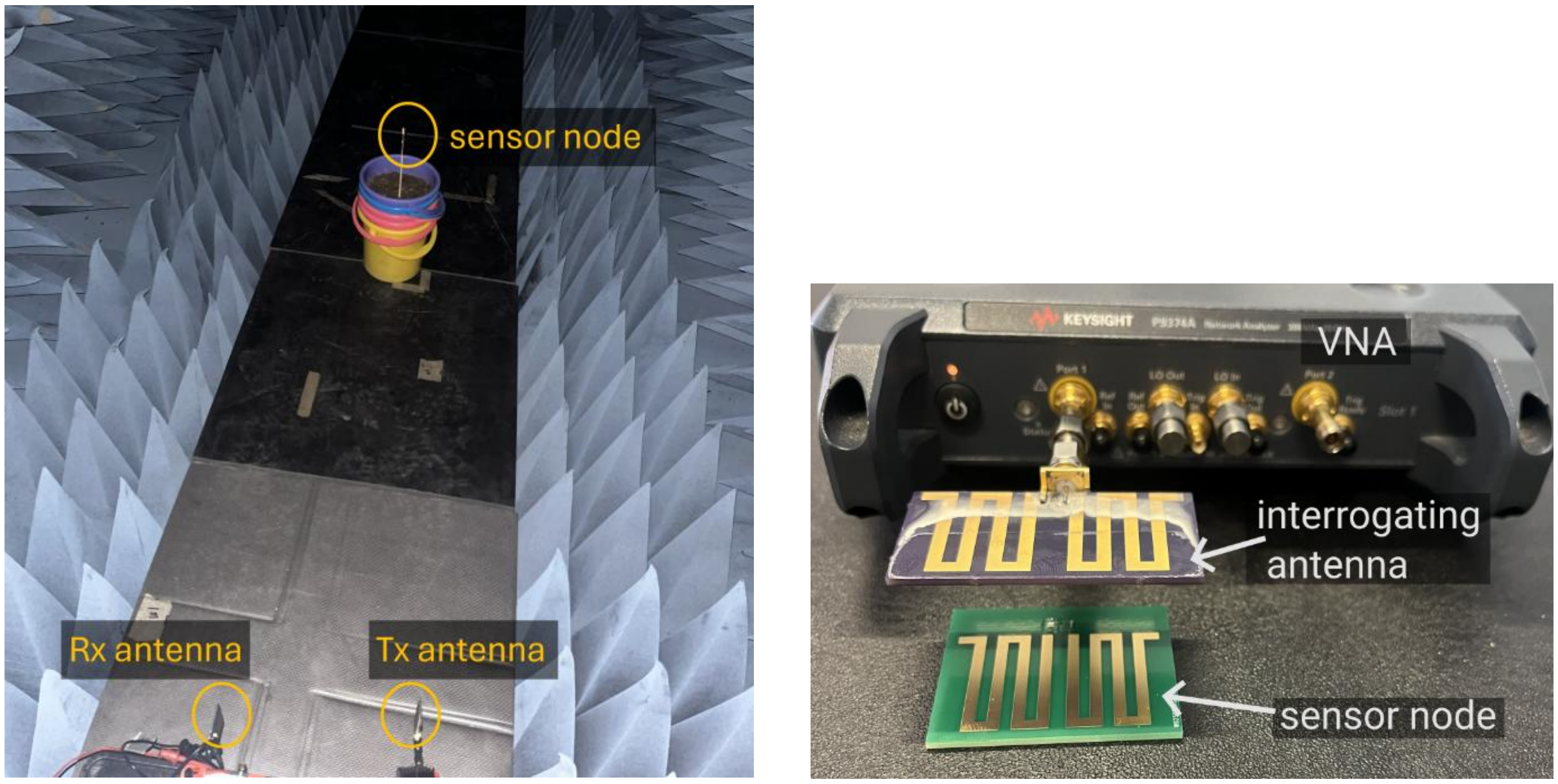

**a**

**b**

**Supplementary Figure 3. a,** The wireless sensor node is placed in a wooden anechoic chamber to limit RF reflections. **b,** Experimental setup for the reported near field measurements. An interrogating antenna is connected to a VNA. The sensor node is placed approximately 3 cm below the interrogating antenna. The VNA is swept and the $S_{11}$ of the interrogating antenna is recorded.

## S7 RF Transceiver Architecture and Data Processing

A National Instruments B200mini software defined radio (SDR) was selected as the basis for the interrogating transceiver. Its full duplex capabilities allow for simultaneous reception and transmission, which is essential for this interrogation scheme. However, the SDR transmit and receive cannot be controlled in real-time. This means that the receiver is active during the transmit phase of the interrogation, and the transmitter remains on during the reception phase of the interrogation cycle. To avoid saturating the RF front-end and to allow the resonator to discharge, two external RF switches (Mini-Circuits ZASWA2-50DR-FA+), with maximal rise and fall times of 20 ns, are used to control signal entry and exit from the SDR. The switch control signal is produced by a waveform generator (Keysight 33500B). To increase transmit power and sensor interrogation range, a power amplifier (Fairview Microwave FMAM5040) is connected to the output signal of the SDR transmit port. A bandpass filter (GPIO labs) for the 902-928 MHz ISM band and a low noise amplifier (Mini-Circuits ZHL-0812HLNX+) are placed after the receive antenna and ahead of the SDR receive port. The final transceiver geometry is illustrated in Supplementary Figure 4 and is similar to a previously reported transceiver for time-gated wireless sensing[2].

The collected voltage samples are post-processed to extract the reradiated energy. At each transmit frequency, samples received during the first 1.25 μs of the detection phase are conserved. To convert the voltage samples into a measure of instantaneous power, each sample is squared. The reradiated energy can then be obtained by calculating the area under the curve. To increase SNR, interrogations are repeated 100 times at each frequency. Finally, for added clarity, results are normalized to values between 0 and 1.

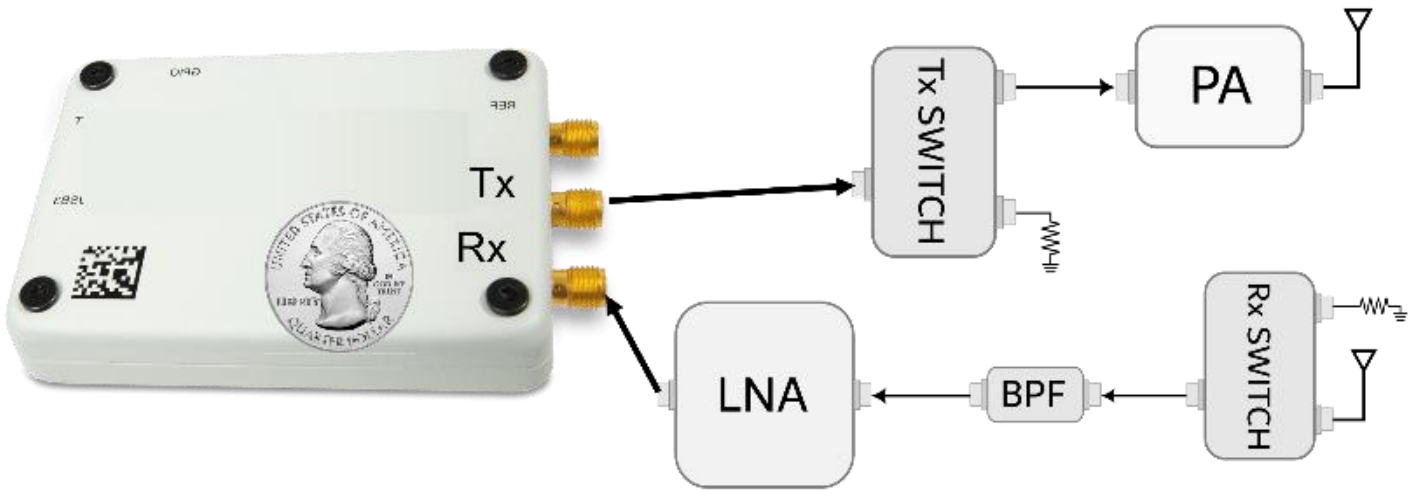

**Supplementary Figure 4.** Block diagram of the RF interrogator transceiver, using a NI B200mini software defined radio. The interrogation timing is controlled by two RF switches. The transmit signal is amplified using a power amplifier, and the signal at the receiver is filtered using a bandpass filter and amplified using a low noise amplifier.

## S8 Wireless Sensor Node Simulations

To gain further insight into the performance of the wireless sensor nodes presented in the main paper, models of each node are built using a combination of finite element analysis (FEA) and circuit modeling. The key simulated components are illustrated as an equivalent circuit model in Supplementary Figure 5a. The circuit is more detailed than the one found in Figure 2a, and includes 2 simple parasitic sub-circuits which are used to capture the parasitic impedances caused by the fabrication of the physical sensor nodes.

An FEA model is built in ANSYS HFSS. This model contains, at a minimum, the sensor node antenna and traces. The FEA results are recorded as an S-parameter matrix and imported into Keysight ADS, where they are integrated with the resonator S-parameters, and the 2 parasitic sub-circuits. The breadth of the FEA simulation varies per sensor node.

## Sensor Node with SMD capacitors

The antenna, traces and SMD capacitors are simulated in ANSYS HFSS, and the resulting S-parameters are imported into Keysight ADS and connected in series with the measured resonator. To account for added inductance due both to the bonding of the resonator to the printed circuit board (PCB), and the solder used to connect the SMD capacitors to the PCB – neither of which are captured in the FEA –, 3 nH of inductance is selected for the “parasitics 1” and “parasitics 2” subcircuits of the sensor node. The resulting simulated frequency response of the sensor node is overlayed with the measured response in Supplementary Figure 5b. Both in simulation and in measurement, the resonant frequency of the sensor node decreases with increasing capacitance. When the capacitance is 2 pF, both the simulated and measured responses have slight rippling at the peak, indicating that a spurious mode is not completely eliminated from the resonator near 913 MHz. The simulated resonant frequency drops by 6.3 MHz when the capacitance is increased from 1 to 2 pF, while the measured frequency drop is more significant at 7.9 MHz. This discrepancy is most likely caused by the parasitic inductance at the SMD capacitor varying for each measurement, as the SMD capacitors were soldered on and off for each measurement. This repeated soldering caused a fluctuating amount of solder to be present at each measurement, varying the parasitic inductance.

## FR-4 Sensor Node

To fabricate the FR-4 sensor node, the biodegradable capacitive sensor is placed on the surface of the substrate and connected to the PCB using copper tape and silver epoxy. Both the sensor and the copper tape overlap with parts of the antenna traces. Because these connections are difficult to model accurately in HFSS, only the FR-4 substrate and traces are simulated using FEA. The expected capacitance values for the capacitive sensor at the 3 measured RH values (40% ≈ 0.44 pF, 60% ≈ 0.46 pF, 85% ≈ 0.53 pF ), and the sensor trace inductance (6.6 nH) are established from previous sensor characterization[19,20] and included in the ADS model as lumped components. To approximate the added trace inductance caused by the copper tape and silver epoxy connecting the sensor to the printed circuit board, as well as the resonator flip chip bonding, 15 nH of lumped inductance is selected for the “parasitics 1” and “parasitics 2” subcircuits of the sensor node. The simulated frequency response of the sensor node is overlayed with the measured response in Supplementary Figure 5c. The simulated sensor node resonant frequencies are larger than the measured sensor node response. However, simulation and measurement cause similar frequency shifts. The simulation results show a 3 MHz decrease in resonant frequency for a 45 % increase in RH, while the measured sensor node resonant frequency decreased by 3.2 MHz. The theoretical minimum detectable frequency shift of this sensor node can be calculated using Equations 1 and 4 of the main paper. From these, we obtain a minimum detectable frequency shift of 0.16 MHz, or approximately 6% RH at low humidity. Currently, the smallest frequency step taken by the interrogator is 0.1 MHz, which limits sensitivity closer to 10% RH at low humidity. To attain the theoretical performance, smaller frequency steps would have to be taken.

The parasitic sub-circuits are simplifications of the complex network of parasitic inductances and capacitances. Further increasing the inductance in simulation would allow the resonant frequency of the sensor nodes to match, but would increase the frequency shifts caused by capacitance. This indicates that the real parasitic sub-circuit is much more complex: the capacitive sensor overlaps with the antenna, the resonator is bonded using conductive epoxy whose shape can’t be accurately predicted, the exact length of copper tape and the conductivity of its adhesive can’t be determined precisely. These results show that further fine tuning of sensor node assembly techniques are required for successful deployment of the sensor nodes in agricultural settings. Drastic improvements in repeatability are expected with a transition to commercial volume manufacturing.

## Mostly Biodegradable Sensor Node

To fabricate the biodegradable sensor node, the biodegradable capacitive sensor is screen printed on the substrate and the antenna made from patterned adhesive copper foil is placed on the surface of the substrate and silver epoxy is used to ensure electrical connection with the other sensor node traces. The antenna, traces and capacitive sensor are simulated in ANSYS HFSS and connected in series with the resonator impedance in ADS. To approximate the added trace inductance caused by the silver epoxy used to connect the antenna and resonator to the sensor node, 11 nH of lumped inductance is selected for the parasitic sub-circuits.

The pink curves in Supplementary Figure 5d show the simulated and measured reradiated energy as a function of frequency for both RHs. In simulation the increase in RH from 40% to 70% causes a 0.9 MHz decrease in resonant frequency, which matches the measured frequency shift. As with the FR-4 sensor node simulations, further increasing the parasitic inductance would decrease the resonant frequencies of the simulated sensor node, but increase the frequency shift caused by changes in capacitance. However, from Supplementary Figure 5d, the biodegradable sensor node parasitics are smaller than those present in the FR-4 sensor node, confirming that a more streamlined assembly process decreases parasitics. Parasitics can be further reduced in the future by using the same fabrication technique for all conductive traces and limiting the use of conductive epoxy. As fabrication and sensor node assembly techniques improve, parasitics will decrease, and sensor node performance will be better captured by simulations enabling successful characterization of sensor nodes ahead of their deployment.

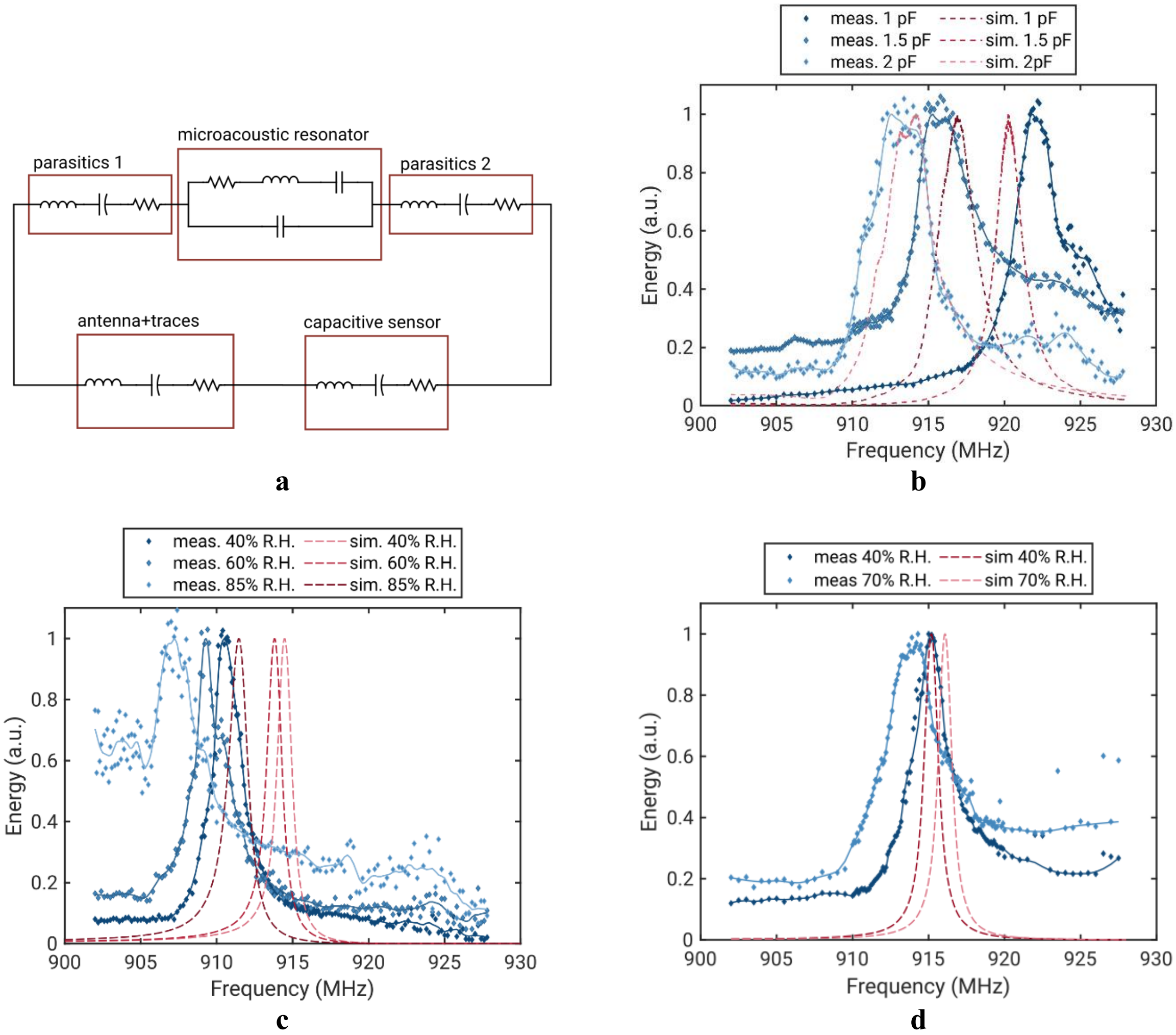

**Supplementary Figure 5. a,** Different sub-circuit components included in the sensor node simulations. **b,** (blue) Reradiated energy as a function of frequency for a sensor node interrogated at 60 cm with three different SMD capacitors. (pink) Simulated frequency response of the sensor node for the same 3 capacitance values. **c,** (blue) Reradiated energy as a function of frequency for the FR-4 sensor node interrogated at 60 cm under three different RH conditions. (pink) Simulated frequency response of the FR-4 sensor node for the same RH values. **d**, (blue) Reradiated energy as a function of frequency for the biodegradable sensor node interrogated at 36 cm under two different RH environments. (pink) Simulated frequency response of the biodegradable sensor node for the same RH values.

## S9 Q Improvement in Multilayer SH-SAW Resonators

Fabrication techniques enabling LT piezo-on-insulator substrates are still relatively novel. The layer stack reported in Supplementary Section 3 was the result of an iterative process with the wafer supplier, and the thinnest LT that could be successfully fabricated at the time. Supplementary Figure 6 shows the admittance response of a fabricated resonator with a $Q_s$ near 4000, the highest obtained using this layer stack. The resonator $f_0$=876.45 MHz is slightly below the desired frequency range. This indicates that the layer stack is optimized for confining acoustic energy for longer wavelengths than required for 900 MHz ISM band operation. Thus, decreasing the thickness of the LT in future fabrication cycles will help boost resonator performance in the ISM band and increase the sensor system interrogation range.

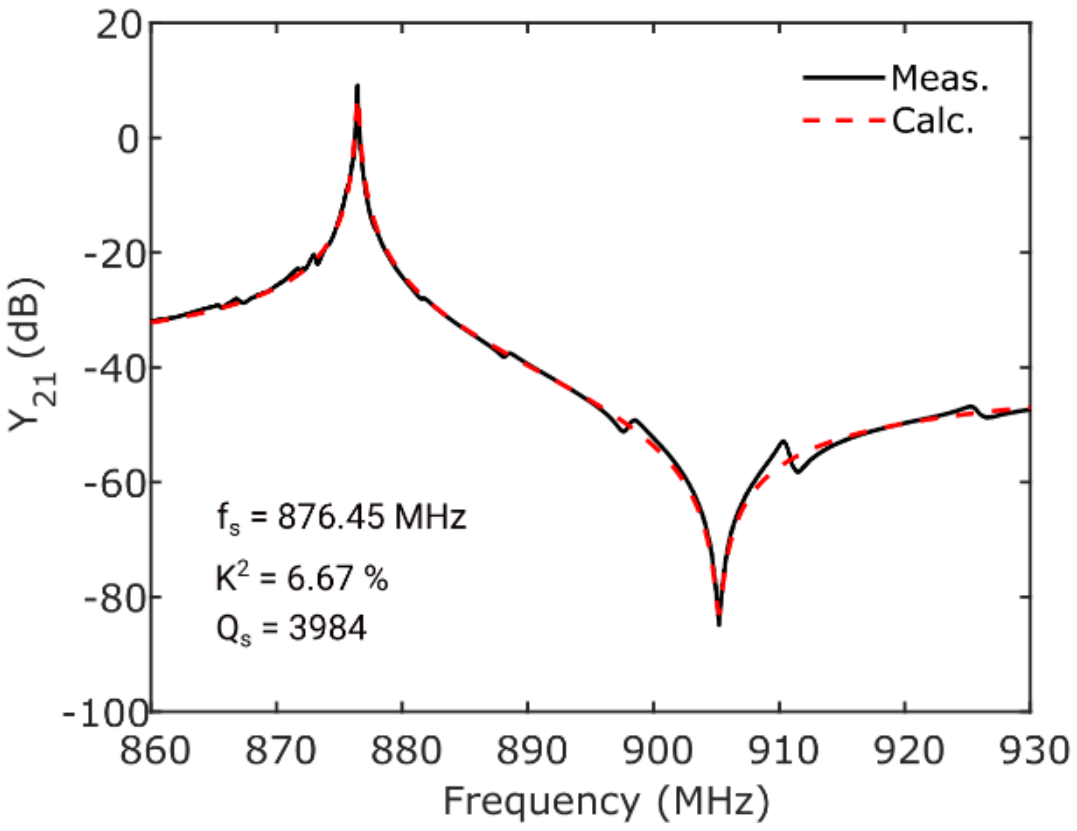

**Supplementary Figure 6.** SH-SAW resonator fabricated on the multilayer substrate. Its $f_0$ (876.45 MHz) is below the 902-928 MHz ISM band. The resonator $Q_s$ = 3984, which is larger than Q-factors obtained on this layer stack when the resonators operate in the ISM band.